\documentclass[sigconf]{acmart}
\usepackage[normalem]{ulem}
\newcommand{\revised}[1]{\textcolor{black}{#1}}

\AtBeginDocument{%
  }
    \usepackage{placeins}
    \usepackage{float}

\copyrightyear{2027}
\acmYear{2027}
\setcopyright{cc}
\setcctype{by}
\acmConference[TEI '27]{Twenty-first International Conference on Tangible, Embedded, and Embodied Interaction}{January 24--27, 2027}{Lisbon, Portugal}
\acmBooktitle{Twenty-first International Conference on Tangible, Embedded, and Embodied Interaction (TEI '27), January 24--27, 2027, Lisbon, Portugal}
\acmDOI{10.1145/3830006.3864397}
\acmISBN{979-8-4007-2848-8/2027/01}

\begin{document}

\title{Spatial++: Investigations in Embodied Interaction Configurations for Co-Creating with Real-Time Generative AI}

\author{Summer Chao}
\email{summerc@andrew.cmu.edu}
\orcid{0009-0007-6769-6400}
\affiliation{%
  \institution{Carnegie Mellon University}
  \city{Pittsburgh}
  \state{Pennsylvania}
  \country{USA}
}
\author{Dina El-Zanfaly}
\email{delzanfa@andrew.cmu.edu}
\orcid{0000-0002-6839-796X}
\affiliation{%
  \institution{Carnegie Mellon University}
  \city{Pittsburgh}
  \state{Pennsylvania}
  \country{USA}
}
    

\renewcommand{\shortauthors}{Chao and El-Zanfaly}

\begin{abstract}
Recent advances in real-time generative AI enable evolving outputs, yet how embodied and spatial interactions support creative engagement beyond screen-based input remains underexplored. We present a research-through-design investigation of three embodied interaction probes: a tangible probe using colored clay, a sound-based probe using musical instruments, and a probe using hand poses and movements. Through a user study (N = 24), we examined how these configurations shaped sense-making, interaction strategies, perceived agency, and co-creation. Our findings show that embodied action enabled immediate exploration and real-time feedback supported experimentation, but perceived agency depended on legible action–output relationships. Participants described co-creation when they recognized their influence while AI introduced variation; when that influence was obscured, unpredictability was experienced as reduced control. Prior embodied experience shaped which configurations felt intuitive. We contribute design considerations for embodied, real-time human–AI co-creation, centered on legible mappings, recognizable human influence, adjustable generative variation, and diverse forms of embodied expression.

\end{abstract}

\begin{teaserfigure}
 \includegraphics[width=\textwidth]{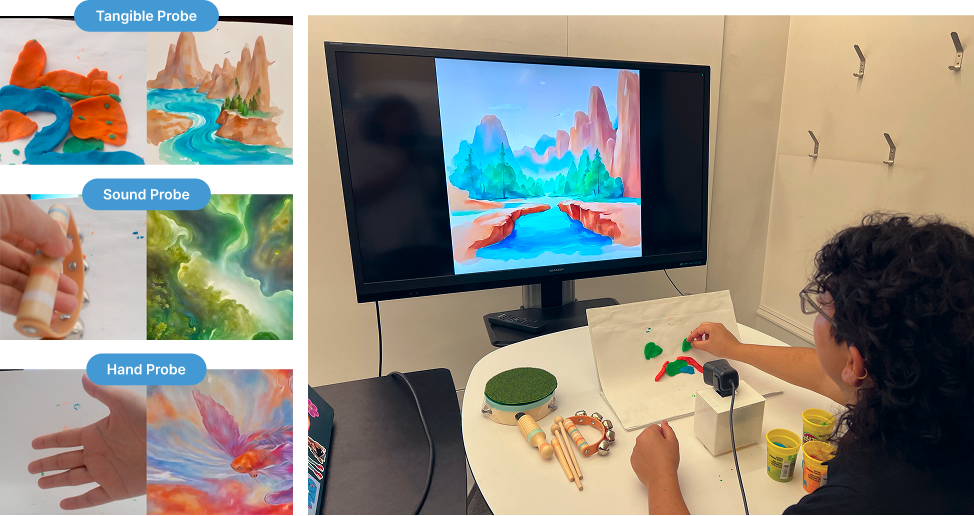}
  \caption{Spatial++, a system for investigating how users co-create with real-time generative AI through three embodied interaction probes: colored clay for spatial composition, musical instruments for temporal exploration, and hand poses and movements for bodily expression.}
  \Description{An interactive generative artwork system translates multi-sensory physical inputs into real-time AI output, as demonstrated by a user seated at a workstation interacting with various tangible mediums. On the left, three distinct input modalities—Hand Probe, Tangible Probe, and Sound Probe—are mapped to corresponding AI-generated artistic outputs. On the right, a user actively manipulates colorful clay in front of a web cam while a large display overhead reflects the generated digital landscape.}
  \label{fig:teaser}
\end{teaserfigure}


\maketitle

\section{Introduction}
Generative Artificial Intelligence (AI) systems are opening new possibilities for creative production, particularly through recent advances in image and video generation \cite{kohSurveyGenerativeModels2024}. Tools such as StreamDiffusion \cite{kodairaStreamDiffusionPipelinelevelSolution2025} further extend these possibilities by enabling outputs to update in real time in response to user input. However, these capabilities are shaped by the interfaces through which generative systems are accessed. Many current generative AI interfaces remain centered on text prompting, requiring users to formulate prompts, wait for generated outputs, and iteratively refine their prompts based on the results \cite{aminComposablePromptingWorkspaces2025, kantosaloModesCreativeHumanComputer2016, kohSurveyGenerativeModels2024}. This interaction paradigm separates users’ creative actions from AI responses, offering limited opportunities for continuous, embodied engagement. Advances in real-time generative AI create new possibilities for bridging this gap, allowing AI-generated outputs to evolve in tandem with users’ ongoing actions.

HCI research has long demonstrated that forms of interaction shape how people perceive, understand, and engage with computational systems \cite{angeliniComparisonThreeInteraction2016}. Tangible user interfaces leverage physical affordances and spatial structure to support direct manipulation and spatial reasoning \cite{ullmerEmergingFrameworksTangible2000}. Gestural interaction supports expressive communication through bodily movement \cite{rautarayVisionBasedHand2015}, while sound provides rich temporal and multisensory experiences that convey information and emotion \cite{hermannSonificationHandbook2011}. Building on these foundations, recent work has begun exploring embodied approaches to generative AI through physical materials, movement, and sound, extending generative interaction beyond conventional text prompting \cite{dourishWhereActionFoundations2001, lindleyHolisticPromptCraft2025, nimiEmbodiedCoCreationRealTime2025, oppenlaenderArtworksReimaginedExploring2025, wadinambiarachchiRevivingReflectioninActionInstilling2026}. Together, these systems suggest that different forms of embodied interaction may fundamentally shape how people engage with generative AI.

We define embodied interaction as interaction through which people make sense of the world and learn through physical and bodily action \cite{dourishWhereActionFoundations2001}. We explore embodied and spatial interactions as ways of extending generative AI beyond conventional screen-based input, allowing people to engage through physical materials, bodily movement, and sound. We use embodied interaction configurations to describe the relationships among embodied actions, sensing mechanisms, and AI-generated responses that together shape how people interact with a generative system. However, we still know little about how people experience different embodied interaction configurations with real-time generative AI, including how they make sense of system responses, develop creative strategies, and perceive agency and co-creation. In particular, it remains unclear how users interpret generative unpredictability and recognize their own contribution in evolving outputs.

We investigate the following research question:

How do embodied interaction configurations shape participants’ experiences of co-creating with real-time generative AI?

We address three subquestions:

\begin{itemize}
    \item What forms of exploration, expression, and control emerge through different embodied interaction configurations during human-AI co-creation?
    \item What role does real-time feedback play in users' sense-making and perceived agency during embodied co-creation with generative AI?
    \item How do users perceive and interpret the generative system's behavior, contribution, and unpredictability during embodied co-creation?
\end{itemize}

To investigate these questions, we designed three embodied interaction probes exploring different relationships between human action and AI generation: spatial composition through colored clay, temporal exploration through sound, and bodily expression through hand poses and movements (Figure \ref{fig:teaser}). The probes are not intended as controlled comparisons between modalities. Instead, we treat them as related embodied interaction configurations that allow us to examine how different relationships between embodied action and AI response shape interaction strategies, sense-making, and perceptions of agency during real-time AI co-creation. We conducted an exploratory within-subjects study with 24 participants. References to screen-based prompting frame the broader design opportunity rather than serve as a comparative baseline. Our analysis focuses on participants’ experiences across the three embodied interaction configurations.

In this paper, we make three contributions:

1- We introduce and articulate three embodied and spatial interaction probes using colored clay, sound, and hand poses and movements as research instruments for investigating forms of co-creation with real-time generative AI beyond conventional screen-based input.

2- We provide empirical insights into how embodied interaction configurations shape sense-making, perceived agency, and co-creation with real-time generative AI. We identify how real-time feedback supports exploration, legible action–output relationships support intentional interaction, and recognizable human contributions shape perceptions of co-creation. Prior embodied experience also influences which configurations feel intuitive.

3- We derive design considerations for embodied, real-time generative AI systems. These considerations include supporting legible action–output relationships, preserving recognizable human contribution, enabling adjustable generative variation, and accommodating multiple forms of embodied expression.

\section{Related Work}
\subsection{\textbf{Real-Time Generative Systems as Materials for Creative Practice}}
Existing research on generative AI has largely focused on prompt engineering \cite{chenUnleashingPotentialPrompt2025, sahooSystematicSurveyPrompt2025}, prompt interfaces \cite{karnatakExpandingGenerativeAI2025, kimGuidedPromptingInterface2026, torricelliRoleInterfaceDesign2024}, and iterative prompt refinement \cite{chenUnleashingPotentialPrompt2025, krishnaUnderstandingEffectsIterative2024}. These approaches commonly structure interaction as discrete cycles in which users formulate a prompt, evaluate the generated output, and revise their instructions \cite{torricelliRoleInterfaceDesign2024}. These workflows separate the articulation of creative intent from the subsequent experience of the result.  

Recent work has begun to explore real-time generative AI as an interactive material for creative practice \cite{nimiEmbodiedCoCreationRealTime2025}. In these systems, AI continuously responds to users' actions, enabling creation to emerge through ongoing feedback. Examples include AI systems that allow dancers to shape music through movement \cite{vechtomovaReimaginingDanceRealtime2025}, machine co-improvisation with musicians that adapts to live performance \cite{borgSomax2Reactive2022}, physical controllers that extend performers' gestures in real time \cite{martinPerformingGenerativeElectronic}, and co-creative drawing agents that simultaneously sketch alongside users on a shared canvas \cite{davisAIDrawingPartner2025}. These systems demonstrate how real-time generation can support improvisation, experimentation, and responsive forms of creative engagement. 

However, this research has often focused on the development of novel interactive systems and interaction techniques \cite{yangReexaminingWhetherWhy2020}. Yet understanding how people experience this continuous interaction requires considering how they interpret and act through their bodies, motivating work on embodied interaction.

\subsection{\textbf{Embodied Interaction for Sense-Making}}
Embodied cognition suggests that perception, movement, and bodily engagement play a fundamental role in how people understand and interact with the world \cite{mehtaActivePathwaysUsing2016}. In HCI, embodiment has been described as the process of engaging with artifacts to construct meaning through action \cite{dourishWhereActionFoundations2001}. Related perspectives on profound embodiment argue that cognition emerges through the dynamic coupling of brain, body, and environment \cite{clarkSupersizingMindEmbodiment2011, vandijkDistributedRepresentationEmbodied2014}. Similarly, Merleau-Ponty emphasizes the primacy of perception and the lived body as the basis through which people experience and make sense of the world \cite{merleau-pontyPhenomenologyPerceptionIntroduction2006}. Together, these perspectives position physical action not merely as a mode of input but as a foundation for sense-making, learning, and creative engagement.

Building on these foundations, we use embodied interaction to describe interaction through which people make sense of the world and develop understanding through physical and bodily action. On this view, action is not only a way of giving input to a system. It is how people explore, form hypotheses, and build understanding, as they act and observe the results \cite{dourishWhereActionFoundations2001}. In the context of real-time generative AI, this framing positions the probes as ways for participants to explore and understand system responses through embodied action, rather than describing their intent in language.

HCI research has shown that embodied and tangible interaction can support exploration by making computational processes perceptible through physical action. Through manipulating physical materials, arranging objects in space, and interacting with responsive systems, users can develop  understandings of how their actions relate to system responses \cite{ullmerEmergingFrameworksTangible2000}. 

Recent work has explored embodied interaction with generative AI through gesture, movement, and performance \cite{kaurBringingLuminAILife2025, lindleyHolisticPromptCraft2025, nimiEmbodiedCoCreationRealTime2025, oppenlaenderArtworksReimaginedExploring2025}, as well as through tangible materials such as building blocks \cite{hanTangibleDiffusionExploring2024}, cubes \cite{lindrupPromptMachineTangible2025}, paper and pen \cite{marcalCreatAIUsingTangible2025}, freehand drawing \cite{deshpandePerceptionsInteractionDynamics2024}, paper cards \cite{hanStageWizardEnhancing2025}, and physical props \cite{zhangWizardPropsMixed2024}. Collectively, these systems establish spatial, gestural, and material forms of interaction, enabling creative intent to be expressed through embodied action rather than relying exclusively on conventional screen-based input.

This work suggests that embodied and spatial forms of interaction could extend creative engagement with generative AI beyond conventional screen-based input, supporting exploration and meaning-making through action. These interactions also raise questions about how users interpret AI’s role during creation, how they develop a sense of control, and when they perceive the interaction as genuine collaboration.

\begin{figure*}[!t]
  \centering
  \includegraphics[width=\textwidth]{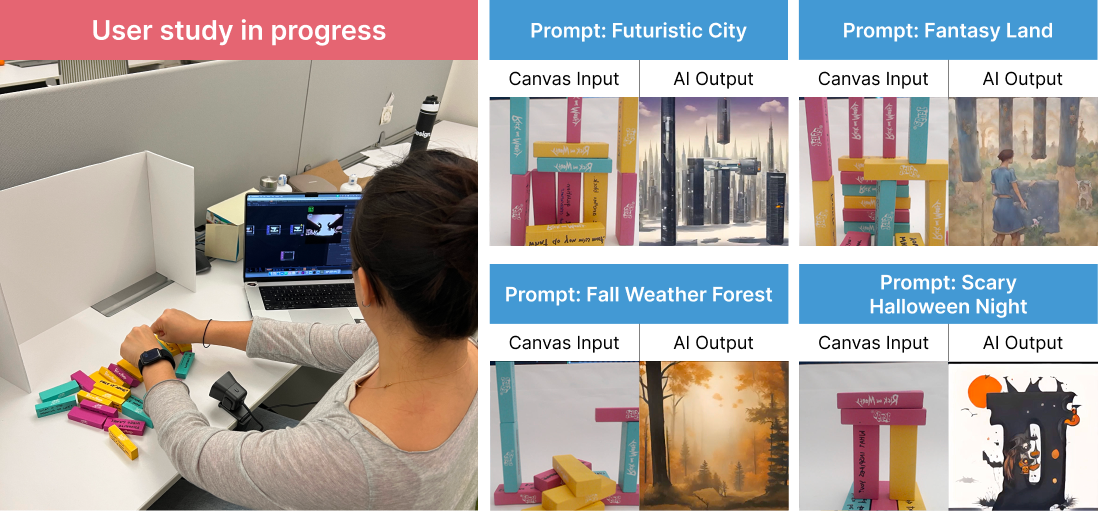}
  \caption{Formative prototype combining Jenga-block arrangements with voice prompting for real-time AI image generation.}
  \Description{A formative prototype showing a participant arranging colorful Jenga blocks on a tabletop. Four examples pair physical block arrangements with AI-generated images corresponding to the prompts Futuristic City, Fantasy Land, Fall Weather Forest, and Scary Halloween Night.}
  \label{fig:jenga}
\end{figure*}

\subsection{\textbf{Human–AI Co-Creation, Agency, and Perceptions of AI}}
The integration of generative AI into creative workflows is supporting forms of creative interaction commonly described as human–AI co-creation \cite{serbanescuHumanAISystemCocreativity2023}. Co-creation has been defined as a process in which two or more agents engage in bidirectional interaction, mutually adapt to one another, and make meaningful contributions toward a shared goal \cite{singhSystematicReviewHumanAI}. Mixed-initiative creative systems describe a more specific form of co-creation in which both human and computer proactively contribute to the creative process rather than one simply executing the other's instructions \cite{deterdingMixedInitiativeCreativeInterfaces2017, yannakakisMixedInitiativeCoCreativity, pourjafarianHandheldToolsUnleashed2023}. From this perspective, creativity emerges through the ongoing interaction between partners, producing outcomes that neither could achieve independently \cite{glaveanuDistributedCreativityThinking2014}.

Recent systems have explored different interaction paradigms for supporting human–AI co-creation. ImaginationVellum, for example, introduces a spatial prompting canvas that enables users to co-create with AI through design sketches \cite{marquardtImaginationVellumGenerativeAIIdeation2025}, while CreepyCoCreator explores collaborative object building with generative AI in virtual reality \cite{raschCreepyCoCreatorInvestigatingAI2025}. The role AI plays within this collaborative process remains an active area of research. Many current generative AI systems continue to position AI primarily as a tool or assistant, where users direct the creative process while AI executes delegated tasks \cite{huDesigningInteractionsGenerative2025, marroneUnderstandingStudentPerceptions2025}. Hu et al. describe this relationship as a delegate–manager model, in which users retain primary creative agency while AI performs assigned tasks \cite{huDesigningInteractionsGenerative2025}. In contrast, more collaborative models position humans and AI as contributors that continuously influence one another throughout the creative process. Prior work suggests that such reciprocal interaction can make AI feel more collaborative, engaging, reliable, and intelligent by enabling ongoing two-way communication rather than one-sided instruction \cite{rezwanaUnderstandingUserPerceptions2022}. The role attributed to a generative AI system may therefore emerge through interaction rather than being determined solely by the system’s technical capabilities. Accordingly, we examine co-creation as a participant perception, asking when participants experienced the reactive generative system as contributing to the creative process rather than attributing independent goals or initiative to it.

A key factor underlying these experiences is the user's sense of agency. Agency refers to the experience of intentionally controlling one's actions and their effects on the external world \cite{haggardSenseAgency2012}, and is closely tied to perceived control and the ability to understand the relationship between action and outcome \cite{wenSenseAgencyPerception2022}. In interactive systems, agency emerges not only from having control over an interface but also from developing an understanding of how the system responds to one's actions. When users can understand and intentionally influence system responses, they are more likely to perceive themselves as active contributors in the creative process \cite{vantrepotteReliabilityAssistanceSystems2023}.

Prior work with Sand-in-the-loop showed how participants developed understandings of an AI drawing agent's behavior through embodied co-creation, without necessarily understanding its technical operations \cite{el-zanfalySandintheloopInvestigatingEmbodied2023}. However, we still know relatively little about how perceived agency and co-creation emerge across different embodied interaction configurations with real-time generative AI. In particular, it remains unclear how users recognize their own contribution in generated outputs, interpret unpredictability as collaboration or loss of control, and negotiate AI's role throughout the creative process.

Overall, our related work establishes real-time AI generation as a resource for responsive creative interaction, embodiment as a basis for sense-making through action, and perceived agency as central to human–AI co-creation. However, these areas have rarely been examined together. Our work investigates how different embodied interaction configurations shape sense-making, perceived agency, recognizable human contribution, and interpretations of generative unpredictability during co-creation with real-time generative AI.

\section{{Research-through-Design and Probe Development}}

This work adopts a Research-through-Design (RtD) approach \cite{zimmermanResearchDesignMethod2007}, using iterative prototyping as a means of investigating how embodied interaction can support co-creation with real-time generative AI. We began with a formative prototype that used Jenga blocks and voice prompting, inspired by prior work that combined tangible building blocks with generative AI to support creative expression in arts and design education \cite{hanTangibleDiffusionExploring2024}. Participants arranged blocks on a white surface while using voice commands to modify the AI prompt. To change the generated scene, users would say a phrase beginning with a trigger word (e.g., “prompt: Halloween night”), which the system recognized and incorporated into the generation prompt (Figure \ref{fig:jenga}).

\subsection{\textbf{Formative Design Exploration}}
We conducted informal testing with 10 students and faculty from our institution. They freely explored the prototype, followed by an open-ended discussion about the interaction and overall design. From these conversations, we identified two key limitations. First, testers questioned the role of the physical blocks, noting that the interaction did not meaningfully depend on Jenga blocks and could have worked with almost any object. While the blocks served as input, they lacked a clear relationship to the generated output and did not contribute meaningfully to the creative process. Second, the voice prompting mechanism proved unreliable and often disrupted interaction due to speech recognition issues.

These findings prompted us to rethink both the materiality of interaction and how users communicate intent to the AI. We explored how prompting could emerge directly through embodied interaction, leading to the development of three research probes. Each probe was designed to investigate a distinct embodied interaction configuration. We selected clay, sound, and hand movement because they foreground complementary qualities of embodied interaction: persistent material composition, where users can iteratively construct and revise physical arrangements; ephemeral temporal expression, where interaction emerges through rhythm and continuous performance; and direct bodily expression, where the body itself becomes the interface for real-time negotiation with AI. Together, these probes allowed us to investigate how different forms of embodied engagement shape sense-making, agency, and experiences of co-creation, rather than to compare input modalities.

\section{{System Design}}
\begin{figure*}[t]
  \centering
  \includegraphics[width=0.8\linewidth]{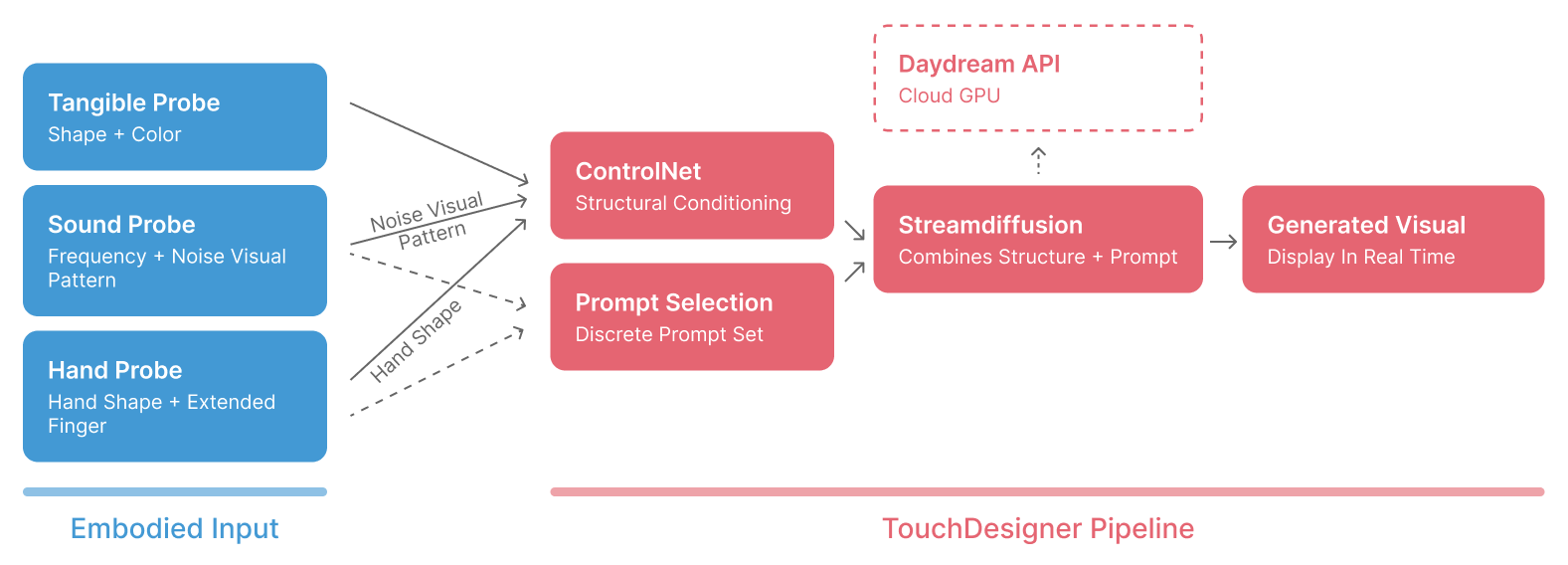}
  \caption{System architecture of the three probes. Each probe provides structural conditioning (via ControlNet), prompt selection, or both to StreamDiffusion, which runs in TouchDesigner with inference through the Daydream API.}
  \Description{The system architecture consists of a multi-modal interaction layer integrated with a TouchDesigner processing pipeline to generate real-time visuals. Physical inputs are captured through three distinct modalities: the Tangible Probe (shape and color), the Sound Probe (frequency and noise visual pattern), and the Hand Probe (hand shape and finger position). These inputs feed structural data—such as visual noise patterns and hand shapes—into ControlNet for spatial conditioning, alongside a discrete prompt selection module. The combined structural conditioning and text prompts are processed via StreamDiffusion, supported by a cloud-based Daydream API on GPU infrastructure, to continuously stream and display the generated artwork in real time.}

  \label{fig:system}
\end{figure*}

\revised{Spatial++ was designed as an embodied environment for exploring world-building with real-time generative AI through three activities: constructing landscapes, introducing mythical creatures, and evoking natural phenomena. These activities informed three embodied interaction probes: colored clay for landscapes, hand poses and movements for mythical creatures, and musical sounds for natural phenomena such as vegetation, fire, and water. Each probe explored a distinct relationship between embodied action and AI generation. The probes operated as separate experiences rather than as components of a unified world. Outputs from one probe did not carry over into another. For example, creatures generated through hand interaction did not carry over into landscapes created with clay. Together, they allowed us to examine participants’ experiences across a broader range of embodied interactions, exploring recurring patterns in sense-making and perceived agency while attending to differences specific to each design. }

\begin{figure}[htbp!]
  \centering
  \includegraphics[width=\linewidth]{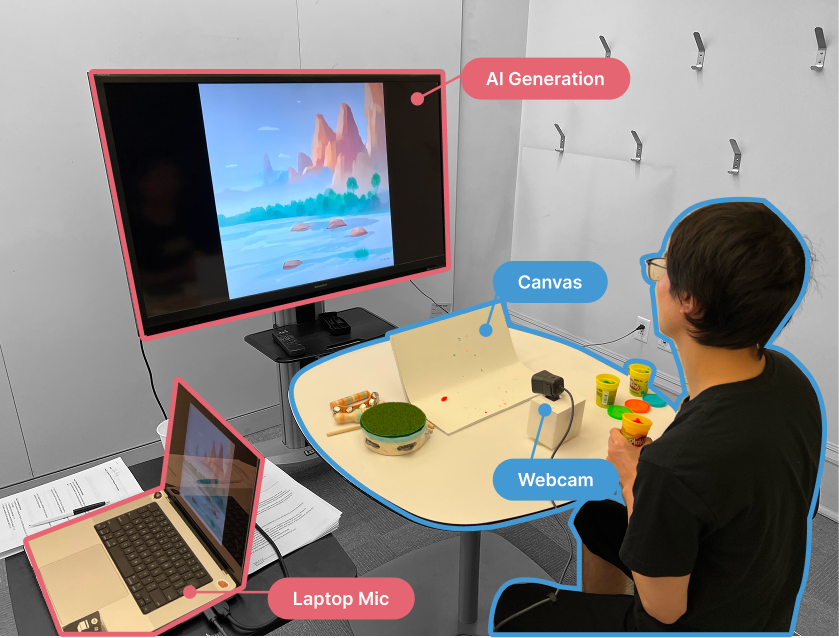}
  \caption{Spatial++ and study setup for the three embodied interaction probes, with webcam and microphone input and real-time AI-generated visual feedback.}
  \Description{The physical setup for the interactive user study is configured to capture multi-modal inputs and present real-time AI visual feedback. A participant sits at the physical interaction workspace ("Canvas"), which features a white background, physical props, and a dedicated webcam positioned to capture spatial and material arrangements. Audio signals are recorded using a nearby laptop microphone ("Laptop Mic"). As the user interacts with the canvas and physical artifacts, the pipeline processes the multi-modal input stream to generate dynamic visuals in real time, which are displayed on a large overhead monitor directly in front of the participant ("AI Generation").}
  \label{fig:setup}
\end{figure}

All three probes connect to a shared real-time generation pipeline (Figure \ref{fig:system}). Depending on the probe, a webcam or laptop microphone captures clay arrangements, musical sounds, or hand poses and movements. These inputs are processed differently in each configuration. The tangible probe uses the captured shape and color of the clay arrangement as structural conditioning for ControlNet. The hand probe uses the detected hand shape as structural conditioning for ControlNet and maps the identity of the extended finger to prompt selection. The sound probe maps detected frequencies to prompt selection, while a generated moving-noise pattern provides the structural conditioning for ControlNet. The conditioned inputs and selected prompts are sent to StreamDiffusion, implemented in TouchDesigner with inference through the Daydream API. Spatial++ then continuously displays updated visuals on a large screen, allowing participants to act in relation to an evolving generated scene (Figure \ref{fig:setup}) and (Table \ref{tab:probe-config}). In this paper, “real-time” refers to continuously updated generation during participants’ ongoing actions, rather than discrete request–response turns.

Although the probes shared the same underlying generation pipeline, they intentionally differed in their sensing methods, mappings, temporal properties, and generated content. They were designed as complementary research instruments rather than controlled variants of a single input modality.

\subsection{\textbf{Tangible Probe with Three Colors of Clay}}

\begin{figure*}[t]
  \centering
  \includegraphics[width=\linewidth]{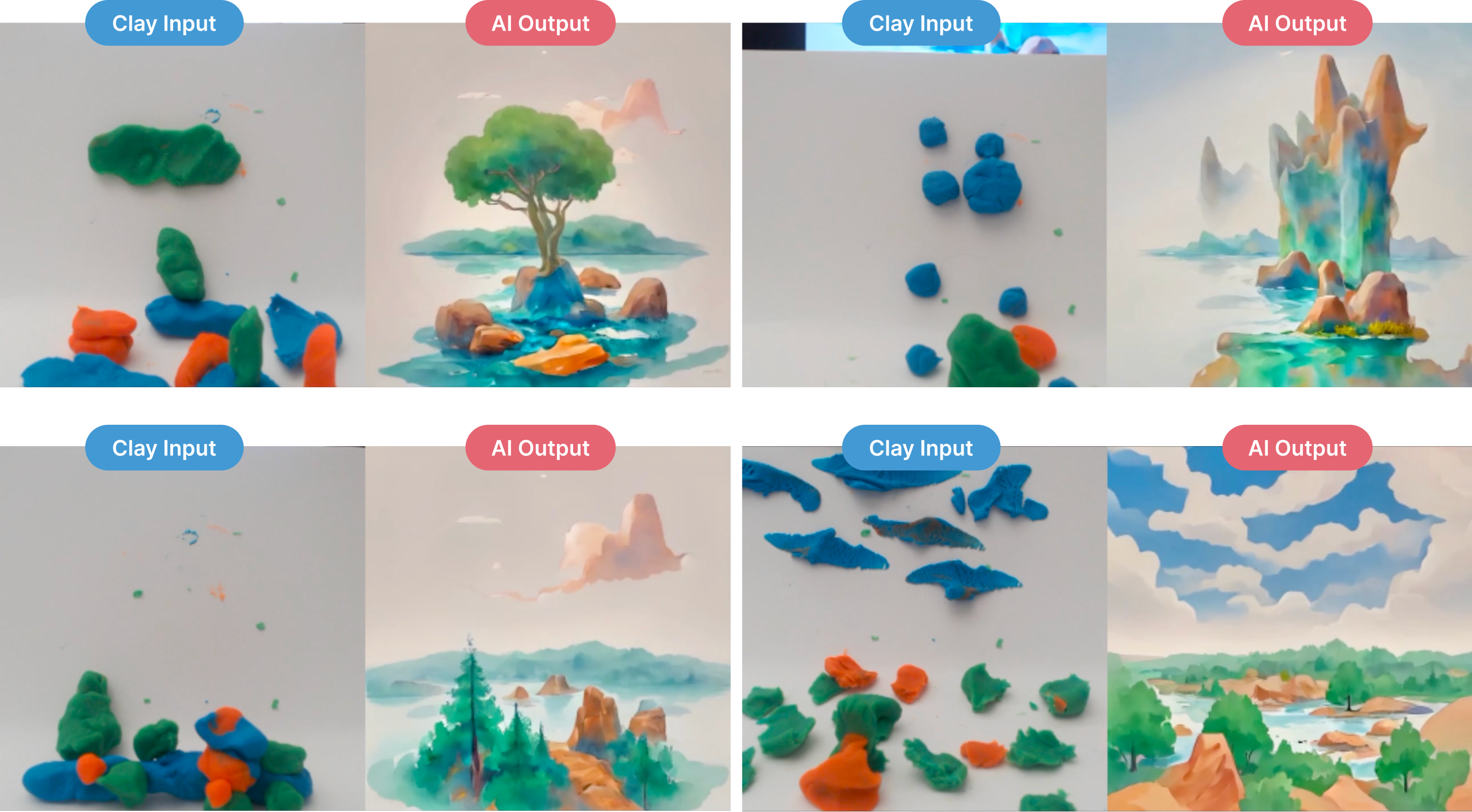}
  \caption{Example colored-clay arrangements and corresponding AI-generated outputs.}
  \Description{Examples of image generation conditioned on tangible clay inputs demonstrate how spatial arrangements, forms, and color choices guide the output composition. As shown across four distinct input-output pairs, physical configurations of green, blue, and orange clay ("Clay Input") directly map to landscape elements in the generated artwork ("AI Output").}
  \label{fig:clay}
\end{figure*}

\revised{The tangible probe enabled participants to construct the landscape of an imagined world through colored clay.} Blue represented water, green vegetation, and orange terrain. The system used color segmentation and webcam images of clay arrangements on a horizontal surface to condition generation based on their color, shape, apparent height, and spatial arrangement. By continuously manipulating the clay, participants could iteratively explore how changes in color, placement, scale, and form influenced the generated landscape. We designed this probe to emphasize spatial composition and material manipulation, allowing participants to shape and refine the evolving scene through direct physical interaction (Figure \ref{fig:clay}).

\subsection{\textbf{Sound Probe with Three Instruments}}

\begin{figure*}[t]
  \centering
  \includegraphics[width=\linewidth]{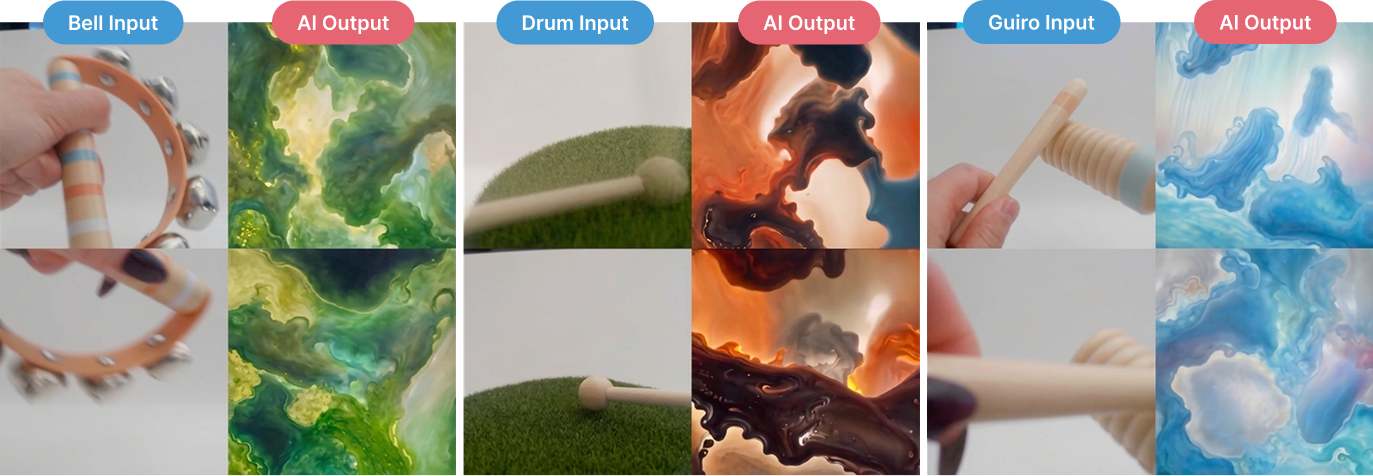}
  \caption{Example musical-instrument inputs and corresponding AI-generated outputs.}
  \Description{Two input–output examples are shown for each of three instruments: bells, a drum, and a guiro. Bell inputs are paired with botanical imagery, drum inputs with fire-inspired imagery, and guiro inputs with aquatic imagery. Each example pairs an instrument input with its corresponding AI-generated output.}
  \label{fig:sound}
\end{figure*}

The sound probe enabled participants to introduce natural phenomena into the imagined world through sounds produced by different instruments. High-frequency bell sounds selected botanical imagery, low-frequency drum sounds selected fire-inspired imagery, and mid-frequency guiro sounds selected aquatic imagery. Each mapping corresponded to a predefined fantasy prompt. These mappings were design choices intended to create distinct visual responses, rather than represent established associations between particular sounds and visual phenomena. This probe emphasized temporal expression and performative interaction. Unlike the tangible probe, sound unfolded over time and disappeared after being played, allowing us to study how ephemeral input influenced participants' interaction with continuously generated visuals (Figure \ref{fig:sound}).

\subsection{\textbf{Hand Probe with Poses and Movements}}
\begin{figure}[h]
  \centering
  \includegraphics[width=\linewidth]{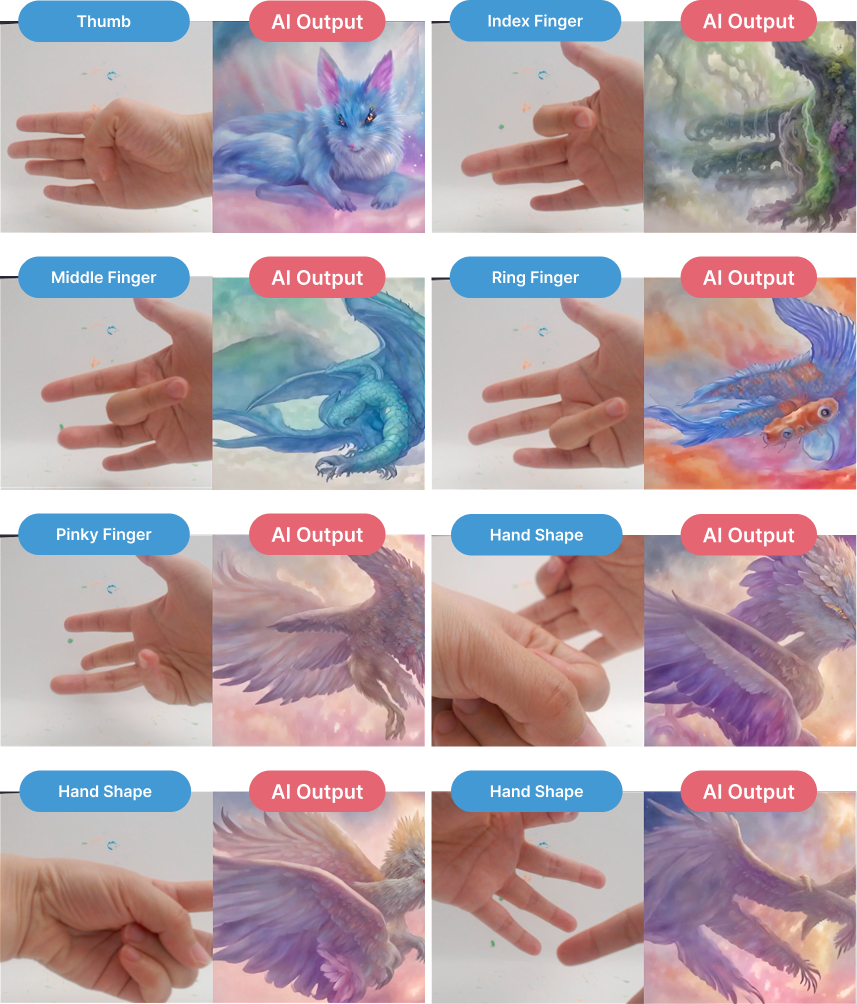}
\caption{Example hand configurations and corresponding AI-generated outputs. Extending a different finger (thumb, index, middle, ring, or pinky) selects a different AI prompt, each associated with a different mythical creature. Within a selected prompt, changes in hand shape continuously influence the generated image (last three panels).}
  \Description{Eight pairs of images show hand configurations and their corresponding AI-generated outputs. In each pair, a webcam photo of a hand appears on the left, beside the AI-generated image it produces on the right. The first five pairs are labeled with the finger being extended and show different results: the thumb produces a fluffy blue cat-like creature on a pink and purple background, the index finger a misty green tree-like landscape, the middle finger a blue dragon, the ring finger an orange and blue fish, and the pinky finger a purple winged creature. The last three pairs are labeled hand shape and show three different hand poses, each paired with a differently posed purple and pink winged creature with feathered wings.}
  \label{fig:hand}
\end{figure}
The hand probe enabled participants to populate the imagined world with mythical creatures through hand poses and movements. Each extended finger corresponded to a different mythical creature and selected its associated prompt, while webcam images of participants’ hand poses and movements continuously provided structural conditioning for generation. This probe emphasized bodily expression and continuous interaction, allowing us to observe how participants interpreted system feedback and adapted their gestures in response to the evolving AI-generated output (Figure \ref{fig:hand}).

\begin{table*}[t!]
  \centering
  \footnotesize
  \setlength{\tabcolsep}{4pt}
  \renewcommand{\arraystretch}{1.05}
  \begin{tabular}{p{1.2cm} p{2.0cm} p{1.5cm} p{0.7cm} p{0.5cm} p{3.0cm} p{5.0cm}}
    \toprule
    \textbf{Probe} & \textbf{Diffusion Model} & \textbf{ControlNet Cond.} & \textbf{Res.} & \textbf{Steps} & \textbf{Prompt Source} & \textbf{Prompt} \\
    \midrule

    \revised{Tangible} &
    SD-Turbo (IDKiro/sdxs-512-dreamshaper) &
    HED + Depth &
    512$\times$512 &
    10 &
    Fixed fantasy landscape prompt. Three colored clays (blue, green, orange) are segmented from the webcam to distinguish water, vegetation, and terrain; the resulting spatial layout provides structural conditioning. &
    Vast natural landscape with forests in pastel green, golden-orange rocks and cliffs, and rivers and lakes flowing in gentle pastel blue currents, watercolor, ethereal fantasy, magical aura. \\

    \addlinespace
    \midrule
    \addlinespace

    Sound &
    SDXL-Turbo (IDKiro/sdxs-512-dreamshaper) &
    HED &
    512$\times$512 &
    1 &
    TouchDesigner Audio Analysis extracts low-, mid-, and high-frequency components from the microphone. Each frequency band maps to a different environmental prompt, while animated noise provides structural conditioning. &
    \begin{minipage}[t]{5.0cm}
    \textbf{Low-Frequency Drum:} Rivers of molten lava flowing and twisting through the air, vibrant red and molten orange, glowing with raw heat and intensity, sparks and fiery fireworks bursting and spiraling like molten pollen, radiant pulses of fiery energy, ethereal watercolor fantasy, magical aura.

    \vspace{4pt}
    \textbf{Mid-Frequency Guiro:} Softly glowing currents of pastel blue and iridescent light drifting and intertwining, gentle waves forming and dissolving around floating jellyfish and swaying coral, particles floating like liquid whispers, ethereal watercolor fantasy, magical aura.

    \vspace{4pt}
    \textbf{High-Frequency Bell:} Radiant waves of green and gold light pulsing like living energy, drifting motes and glowing spores swirling among moss-covered vines and delicate flowers, soft textures expanding and contracting like breathing foliage, ethereal watercolor fantasy, magical aura.
    \end{minipage} \\

    \addlinespace
    \midrule
    \addlinespace

    Hand &
    SDXL-Turbo (IDKiro/sdxs-512-dreamshaper) &
    HED &
    512$\times$512 &
    1 &
    MediaPipe detects hand landmarks and identifies the extended finger. The extended finger selects a mythical-creature prompt, while the detected hand pose continuously conditions image generation. &
    \begin{minipage}[t]{5.0cm}
    \textbf{Index Finger:} Colossal moss-covered giant, thick vines cascading like hair, soft lush moss textures pulsing with pastel green, gold, and soft pink glow, drifting motes of light swirling along its form, ethereal watercolor fantasy, magical aura.

    \vspace{4pt}
    \textbf{Middle Finger:} Majestic dragon with shimmering scales in pastel green and soft blue gentle glow radiating along its body, ethereal watercolor fantasy, magical aura.

    \vspace{4pt}
    \textbf{Ring Finger:} Celestial koi with scales shimmering in pastel soft red and orange gentle glow radiating along its body, particles of light floating around it, ethereal watercolor fantasy, magical aura.

    \vspace{4pt}
    \textbf{Pinky Finger:} Griffin with feathers shimmering in pastel gold and soft pink, wings radiating faint sparks, body pulsing with molten light along its form, ethereal watercolor fantasy, magical aura.

    \vspace{4pt}
    \textbf{Thumb:} Mysterious nocturnal creature with fur shimmering in pastel silvers, blues, soft pinks, and touches of gold, sleek elegant body, glowing eyes casting soft radiant pulses, drifting motes of light surrounding its form, ethereal watercolor fantasy, magical aura.
    \end{minipage} \\

    \bottomrule
  \end{tabular}
  \vspace{2pt}
  \caption{System configuration and prompts for each embodied interaction probe.}
  \label{tab:probe-config}
\end{table*}

\begin{figure*}[t]
  \centering
  \includegraphics[width=\linewidth]{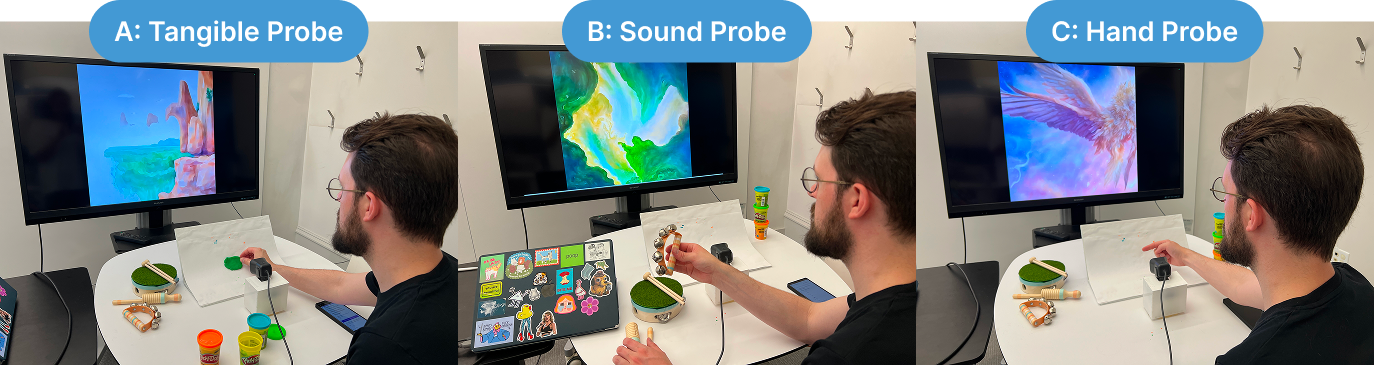}
  \caption{Participants interact with three embodied generative AI probes: (A) manipulating colored clay to shape a generated landscape, (B) producing sounds to influence continuously evolving abstract imagery, and (C) using hand and finger gestures to generate and transform abstract creatures. Each probe translated participants' input to real-time output displayed in front of them.}
  \Description{Participants interact with three embodied generative AI probes during the user study: (A) Tangible Probe: sculpting colored clay to construct scenic landscapes, (B) Sound Probe: playing acoustic instruments to drive fluid, evolving abstract imagery, and (C) Hand Probe: using hand gestures to generate and manipulate mythical creatures. Real-time visual feedback is streamed directly to an overhead monitor in front of each participant.}
  \label{fig:study}
\end{figure*}

\section{Study Design}

We conducted a within-subjects exploratory study with 24 participants, each of whom interacted with all three embodied interaction probes. Experiencing every probe allowed participants to reflect on similarities and differences
across interaction configurations (Figure \ref{fig:study}). Because the probes were designed as complementary embodied interaction
configurations rather than controlled variants, we do not attribute observed differences to input modality alone or treat
one configuration as superior.

Participants were recruited through email and word of mouth. They came from creative and technical backgrounds, including interaction design, UI/UX design, industrial design, spatial design, landscape architecture, computational design, visual communication, and engineering. Twenty participants reported prior experience using tools based on large language models, such as ChatGPT. Sessions lasted approximately 45 minutes in a lounge at our institution. The study was approved by our Institutional Review Board (IRB), and all participants provided informed consent.

The order of the three probes was fully counterbalanced, with four participants completing each possible sequence to reduce order effects.

\subsection{\textbf{Procedure}}
Each probe consisted of two phases. In Phase 1 (Free Exploration), participants explored the system while thinking aloud without being told how embodied actions mapped to AI generation. They were not assigned a specific creative outcome but were encouraged to investigate how their actions influenced the generated imagery. This phase captured how they inferred mappings, formed hypotheses, and developed initial interaction strategies. Before interacting with the first probe, participants were told that the system generates images in real time from their input using a generative AI model. They were not told how their actions mapped to the output.

In Phase 2 (Guided Exploration), we explained the mapping if participants had not already identified it accurately. Participants then interacted with the same probe again to examine how understanding the mapping influenced their experimentation, sense of control, and co-creative engagement. We used these phases to observe the progression from exploratory to intentional interaction rather than as experimental conditions.

After completing both phases, participants completed a questionnaire containing four 7-point semantic-differential items capturing perceived co-creation, predictability, control, and playfulness. The four items were Tool–AI Co-Creator, Predictable–Unpredictable, Not Much Control–A Lot of Control, and Not Playful–Very Playful. Participants then completed a semi-structured interview about their interpretation of the mappings, interaction strategies, bodily engagement, and perceptions of agency. This sequence was repeated for all three probes.

\subsection{\textbf{Data Collection and Analysis}}
We collected think-aloud recordings, post-probe interviews, observational notes, and survey responses. Qualitative data were analyzed using thematic analysis. Both authors independently reviewed and coded the full qualitative dataset. Initial codes were informed by the research questions and sensitizing concepts such as mapping discovery, control, predictability, bodily engagement, surprise, creative intent, and perceived co-creation, while additional codes were developed inductively. Differences in interpretation were discussed until the authors reached a shared thematic structure describing how participants understood AI behavior, developed interaction strategies, and experienced agency across the three embodied interaction configurations.

Survey responses were analyzed descriptively to contextualize the qualitative findings rather than to compare probes statistically. Participant counts indicate how many participants explicitly expressed a perspective and should not be interpreted as measures of a theme's importance. Counts are non-mutually exclusive because participants could express multiple perspectives across the probes.

\section{Findings}
We first summarize what each interaction probe revealed, then present six cross-cutting themes that emerged across the study. All reported means use 7-point semantic-differential scales. 

\subsection{\textbf{Probe-specific findings}}
\subsubsection {\textbf{Tangible Probe: Spatial Composition}}

\begin{figure*}[t]
  \centering
  \includegraphics[width=0.7\textwidth]{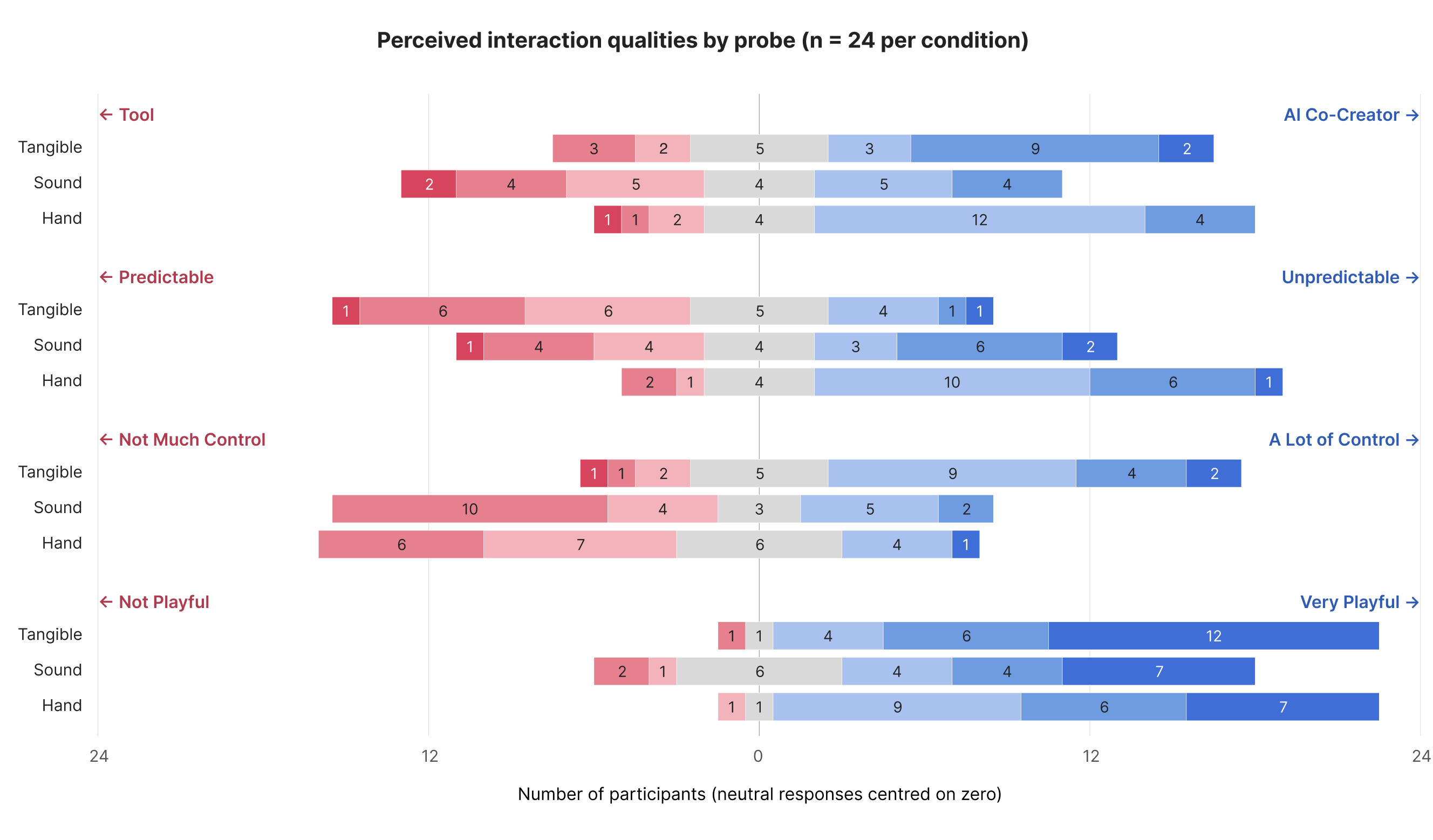}
  \caption{Distribution of participant ratings (N = 24) across four semantic-differential dimensions for the tangible, sound, and hand probes. Each bar shows how many participants chose each of the seven response values, with counts inside the segments. Neutral responses (4) are centered at zero. Darker pink and blue shades indicate stronger alignment with the left- and right-hand anchors, respectively.}
  \Description{Diverging stacked bar chart of participant ratings (N = 24) on four 7-point semantic-differential items for the tangible, sound, and hand probes. Each bar splits responses into the left-hand anchor, neutral, and right-hand anchor, with neutral responses centered at zero. Tool versus AI Co-Creator: 14 participants leaned toward AI Co-Creator for the tangible probe, 9 for the sound probe, and 16 for the hand probe. Predictable versus Unpredictable: the tangible probe leaned toward Predictable (13 participants), the sound probe was split (9 Predictable, 11 Unpredictable), and the hand probe leaned toward Unpredictable (17 participants). Not Much Control versus A Lot of Control: the tangible probe leaned toward A Lot of Control (15 participants), while the sound and hand probes leaned toward Not Much Control (14 and 13 participants). Not Playful versus Very Playful: 22 participants rated the tangible probe and 22 the hand probe on the playful side, compared with 15 for the sound probe.}
  \label{fig:probe1}
\end{figure*}

Participants approached the tangible probe by constructing and refining spatial compositions with colored clay. Ratings leaned toward co-creation (M = 4.79), and participants reported some capacity to intentionally steer the generated imagery (M = 4.67 for control).  The interaction was perceived as relatively predictable (M = 3.50; lower scores indicate greater predictability),  and participants could anticipate how changes to the colored clay arrangement would influence the output. As P23 explained, "Feels a lot like co-creating. This one I felt like I had a little more control to affect what I've seen." Similarly, P12 described the generation as predictable, commenting that "I cannot see so many variations. The outcome was very predictable." Participants also found the interaction highly playful (M = 6.08). P6 attributed this to the material itself, explaining that the soft, malleable texture of the clay made it enjoyable to shape while immediately seeing the resulting changes in the generated imagery (Figure \ref{fig:probe1}).

\subsubsection{\textbf{Sound Probe: Temporal Exploration}}

\revised{Participants engaged with the sound probe by exploring how different sounds influenced the evolving visual output over time. The co-creation rating was M = 3.75, suggesting that participants often perceived the AI as responding to, rather than collaboratively shaping, their musical input. Predictability was rated M = 4.25, reflecting participants' descriptions of the generated imagery as spontaneous and difficult to anticipate. As P11 described, the interaction felt "more unpredictable. A lot more spontaneous." Participants also reported a limited sense of control (M = 3.38), with several noting that the mapping between sound and image offered limited precision. P17 explained, "You don’t have a ton of control... there’s not a lot of nuance."}

\revised{These experiences may partly reflect limitations in the probe's implementation. The TouchDesigner-based audio pipeline could not reliably distinguish instrument frequencies, limiting the precision with which musical input was translated into AI generation. This sensing limitation, together with the probe's prompt mappings, may have contributed to participants' perceptions of limited control and predictability. Therefore, these findings should be understood in relation to the complete sound interaction configuration, rather than attributed solely to temporal interaction.}

\revised{Despite these constraints, participants found the interaction enjoyable and exploratory, as reflected in its playfulness rating (M = 5.17). P10 described it as "a playful experience," explaining that they enjoyed "exploring the relationship between sound and visuals."}
\subsubsection {\textbf{Hand Probe: Bodily Expression}}

The hand probe encouraged participants to explore AI generation through continuous bodily movement. They described the interaction as expressive and dynamic, resulting in a mean co-creation rating of 4.54. The predictability rating (M = 4.83) was consistent with participants’ descriptions of unexpected outcomes. Rather than viewing these surprises negatively, many described them as opportunities for exploration. P9 explained that the interaction was "more of a surprise... unexpected. And then it's good to know. It's inspiring in a way." Participants reported a moderate sense of control (M = 3.50), often describing the interaction as a process of learning to work with the system rather than directly commanding it. P2 reflected that they eventually learned to return to hand positions \revised{they} liked, making the interaction feel increasingly precise over time. Participants also rated the interaction as highly playful (M = 5.71). P10 summarized the experience by saying, "It's so fun. Full of surprises. It's very dynamic. This creates a lot of variations for me to explore."

\subsection {\textbf{Cross-Probe Findings}}
Across the three probes, we identified six cross-cutting themes concerning participants’ sense-making, perceived agency, and experiences of co-creation.
\subsubsection {\textbf{Embodied Interaction Felt Intuitive, Approachable, and Grounded in Prior Experience}}
Fifteen of the 24 participants described embodied interaction as natural and easy to begin using, even before fully understanding the action–output mappings. P22 explained that hand interaction was intuitive because "there's only your hands, you don't need any other tools. [It's the] easiest way to make things," while P14 noted that it "is directly connected to your body."

Five participants specifically highlighted clay's flexibility and malleability. P23 described it as "flexible, physical... You can take it apart, put it back together," while P5 appreciated being able to quickly shape compositions and immediately see the generated result. Participants also valued the sound probe for its immediacy and embodied qualities, with P7 describing the synchronization between musical input and AI output as "seamless."

Embodied interaction was also seen as lowering barriers to AI use. Fourteen participants suggested it could make AI more accessible for people who struggle with text-based interfaces. P22 described it as "very intuitive, accessible to a wide range of people," while P24 appreciated that it did not require technical expertise. Participants also envisioned different accessibility benefits, such as sound interaction for people with limited mobility (P8) and hand interaction for supporting children's imagination (P14).

Nine participants drew on their prior experiences with text prompting to contrast it with the probes. P6 explained that text prompting created pressure to "ask good questions to get good answers," whereas manipulating clay encouraged playful exploration. Similarly, P13 reflected that "prompting is always really hard to begin. But for this one, I just need to pick up the colored clay."

However, intuitiveness depended on participants' prior embodied experience rather than embodiment alone. Eight participants found particular probes more natural because they aligned with existing skills or creative practices. P20 preferred tangible interaction because \revised{they} considered \revised{themselves} "more hands-on," P5 connected clay manipulation to \revised{their} landscape design background, and P16 found hand interaction most expressive because "my first form of expression was dance."

\subsubsection {\textbf{Mapping Legibility Supported a Shift from Exploration to Intentional Action}}

Within the study’s two-phase procedure, participants initially explored the probes to infer their behavior and subsequently pursued more intentional outcomes after identifying or being shown the mappings. During the free exploration phase, they experimented with different actions, observed the generated outputs, and searched for relationships between embodied input and AI response. Without understanding the mappings, participants often described the interaction as confusing or difficult to control. As P21 explained, "Initially, I didn't know the mapping... Once I figured out what the color was, I had an idea in my mind." Similarly, P10 struggled to identify "a clear correlation" between sound patterns and generated visuals, while P13 initially moved \revised{their} hands "randomly" before discovering meaningful gestures.

After the mappings were identified or explained, participants shifted toward pursuing specific outcomes and refining their creations. P24 described "understanding the rules" before intentionally trying to achieve desired results, while P4 adjusted the placement of colored clay to better match \revised{their} intended composition. P23 similarly remarked that the hand interaction felt like \revised{they} had "more control once you explain the system to me." Some participants also explored the system’s capabilities to inform their plans for future use. For example,  P7 used hand interaction to rapidly explore ideas and identify preferred outcomes that they could later recreate in a more permanent form. Within this procedure, mapping legibility supported participants in moving from exploratory probing toward more intentional interaction.

\subsubsection {\textbf{Real-Time Responsiveness Supported Experimentation and Sense-Making}}
Fifteen participants identified real-time responsiveness as one of the system's defining qualities. Drawing on their prior experiences with text prompting, participants described the probes’ immediate feedback as dynamic, engaging, and supportive of understanding the system’s responses. P9 contrasted traditional prompting, which involved repeated delays between prompts and outputs, with the embodied system that responded "simultaneously." Likewise, P10 described it as "more hands-on" and "more reactive to body movement," while P19 appreciated how continuous updates replaced the "discrete communication pattern" of text prompting.

Seventeen participants also described real-time interaction as a flexible, low-commitment medium for exploration. P17 compared it to sketching: "It's super fast. Anybody can do it." P15 similarly valued being able to continuously adjust the interaction without commitment. Drawing on \revised{their} previous experience with text prompting, P11 explained that immediate feedback created "more room for trying out new things" than text prompting, where \revised{they} would "think for a very long time before I type."

Ten participants explicitly described using the continuous feedback loop to understand the system. P24 explained that "you figure out the rule and try to bend the rule. More like a dialogue," while P21 used changes in shape, color, and placement to understand the clay mapping. P10 similarly valued the hand probe's "very direct feedback." Taken together with the mapping findings, these accounts suggest that real-time responsiveness supported rapid experimentation, but did not itself ensure perceived agency. Participants moved toward more intentional action when repeated feedback made action–output relationships sufficiently legible to anticipate, reproduce, and strategically use.

\subsubsection {\textbf{Unpredictability Was Experienced as Both Inspiring and Difficult to Control}}

Participants expressed mixed reactions toward AI's unpredictable behavior. Thirteen participants viewed unexpected outputs as a source of inspiration. P16 explained that "the main thing that you get out of it is surprise," while P9 described the interaction as feeling like co-creation because the unexpected results were "inspiring in a way." P11 likened the system to a "magical brush" that produced harmonious results even from chaotic compositions, and P10 appreciated how the variation "keeps giving me surprises."

In contrast, ten participants felt unpredictability reduced their sense of control. P2 explained that small changes could unexpectedly transform the entire image, making it difficult to achieve intended outcomes. Likewise, P20 felt \revised{they were} "not fully in control" because the hand mappings were inconsistent, while P19 felt the AI became more dominant when the outputs were difficult to direct. These differing responses suggest that participants valued unpredictability differently depending on what they expected AI to contribute during the creative process.

\subsubsection {\textbf{Co-Creation Emerged When Generative Variation Preserved Recognizable Human Influence}}

Fourteen participants described co-creation as requiring meaningful contributions from both themselves and the AI. P16 compared the interaction to "a dance where you're responding to each other," while P9 explained that the AI was "also putting this input without just giving the exact answer that I'm requesting," making the experience feel collaborative rather than tool-like.

Twelve participants further emphasized that co-creation depended on their own contributions remaining recognizable in both the process and the outcome. P20 distinguished co-created content from AI-generated content by explaining that AI became a collaborator only when it refined something \revised{they} had already created. Likewise, P22 valued the clay probe because "I want some of my input and some from AI." Participants also associated co-creation with the degree to which their actions influenced the generated output. As P23 summarized, "it's about how much control you get and how much your input affects the creation." When participants could recognize traces of their own embodied actions in the generated result, they perceived it as co-created rather than generated solely by AI.

These accounts connect perceived agency, unpredictability, and co-creation. When participants could understand how their actions affected the output and recognize traces of those actions in the result, AI-generated variation could be interpreted as a creative contribution. When the system’s variation obscured their influence or displaced their intent, unpredictability was instead experienced as reduced control or AI dominance. Co-creation therefore depended not on unpredictability alone, but on whether generative variation preserved a legible relationship to participants’ contributions.

\subsubsection {\textbf{Embodied Interaction Expanded Perceived Possibilities of AI Use}}

\revised{Fifteen participants described how the probes broadened their understanding of how they could engage with generative systems. They previously relied almost exclusively on text-based input.} P5 explained that they had "never use[d] tangible input to change AI," but felt there was "so much potential" in embodied interaction, particularly for design tasks. Similarly, P15 became "more aware of the different ways to get input to AI," while P9 contrasted the probes’ continuous feedback with the prompt-writing and revision cycle they had encountered previously.

However, these experiences did not necessarily change participants' overall perception of AI. Several continued to describe AI primarily as a tool while recognizing that embodied interaction provided richer ways of engaging with it. As P8 summarized, "AI [is] still a tool. But there are more ways of interacting." Likewise, P13 explained that the experience did not fundamentally change \revised{their} perception of AI, but made it "more enjoyable," while P10 reflected that it revealed a more creative side of AI beyond productivity.

\section{Discussion}

Across our findings, perceived agency and co-creation emerged through a progressive process rather than from embodiment or real-time responsiveness alone. Embodied interaction provided participants with an immediate way to begin acting on the system, while real-time feedback allowed them to observe the consequences of those actions and iteratively develop an understanding of the system's behavior. As action–output relationships became more legible, participants developed a stronger sense of agency because they could anticipate, reproduce, and intentionally use particular interactions. Co-creation emerged when participants could recognize how their own actions shaped the evolving output while also experiencing the AI as making meaningful creative contributions beyond simply reproducing those actions. When this relationship became difficult to perceive, the same generative variation was interpreted as reduced control rather than collaboration.

\subsection{\textbf{Real-Time Feedback Supports Sense-Making and Strengthens Agency}}

Real-time feedback supported participants' sense-making by making the consequences of embodied actions immediately visible. The continuous action–output loop allowed them to test how particular actions influenced the generated imagery. They developed workable understandings of the system's behavior, transforming an initially opaque generative process into one that could be understood and strategically engaged with \cite{rezwanaConceptualModelsBasis}. Participants' sense of agency emerged not simply from immediate feedback, but from being able to anticipate, reproduce, and intentionally use action–output relationships. As P9 explained, realizing the system could "read each of my fingers" gave them "agency of controlling it."

This finding aligns with research defining agency as the experience of controlling one's actions and their effects on the environment \cite{limerickExperienceAgencyHumancomputer2014}. Prior work likewise shows that immediate feedback and clear sensory mappings strengthen agency by making action–effect relationships more apparent \cite{haggardVoluntaryActionConscious2002, rezwanaUnderstandingUserPerceptions2022}, while embodied interaction supports learning and mental model construction through physical engagement \cite{liMetaAnalysisTangibleLearning2022}. Our findings extend this work by suggesting that responsiveness alone was insufficient. Participants continued to experience limited control when mappings remained difficult to interpret. Whether participants discovered mappings through exploration or learned them through explanation, their accounts linked more intentional interaction to understanding how their actions shaped the output.

These findings also resonate with perspectives that frame generative AI as a creative material rather than a command-driven tool \cite{anderssonMaterialThoughtGenerative2026, holmquistIntelligenceTapArtificial2017, windlItNotAlways2022, manovichMediumThatThinks2026}. Participants iteratively acted, observed the system’s “back-talk,” and adjusted their behavior, echoing Schön’s notion of a reflective conversation with materials  \cite{schonReflectivePractitionerHow2009}. Real-time feedback therefore contributed to perceived agency by enabling an ongoing dialogue through which participants progressively understood the system’s behavior and adapted their actions in response.

\subsection{\textbf{Recognizable Human Contribution Shapes Perceptions of Co-creation}}
Participants’ accounts linked perceived co-creation to maintaining a recognizable relationship between their embodied actions and the evolving generated output. This relationship also shaped how participants interpreted AI's unpredictability. Participants who viewed AI as a creative collaborator welcomed unexpected outputs when they expanded upon their ideas while preserving traces of their own contribution, consistent with prior work describing AI as an inspirational partner during ideation \cite{kalvingWhereAIDesign2024, liuHumansAIUnderstanding2025}. In contrast, participants who expected AI to function primarily as an assistant viewed the same unpredictability as a loss of control when it obscured their creative intent, echoing prior findings that designers prefer to retain authorship and final decision-making authority  \cite{mcguireEstablishingImportanceCocreation2024, tsaoPerceptionsIntegrationGenerative2026}. 

These expectations align with research showing that AI may be perceived as a tool, assistant, collaborator, or manager depending on its level of initiative and the degree of control retained by the user \cite{mainGuruPartnerPencil2020, singhSystematicReviewHumanAI}. Importantly, initiative and unpredictability are not equivalent: a system may respond directly to user input while still producing unexpected outcomes. Rather than remaining fixed, these roles emerge through interaction as users negotiate creative ownership and responsibility \cite{singhSystematicReviewHumanAI}. Prior work further suggests that creative background influences these expectations, with musicians and dancers often embracing computational uncertainty, while other creators prioritize predictability and control \cite{loorparedesEmergingParadigmsMusic2025, wallaceBreakingRealismExploring2024, dangChoiceControlHow2023, davisCoCreativeDrawingAgent2016}. Designers and artists likewise differ in the collaborative roles they expect AI to perform. Although our study was not designed to compare expertise groups, these perspectives help explain the variation we observed.

These accounts suggest two related design concerns: making the relationship between action and system response understandable, and keeping users’ contributions recognizable as generated outputs change. The former supported intentional interaction; the latter shaped whether participants interpreted generative variation as a creative contribution or as a loss of control. Supporting adjustable variation, stable mappings, and opportunities to revisit preferred outcomes may better accommodate diverse creative practices and expectations of co-creation \cite{mcguireEstablishingImportanceCocreation2024}.

\subsection{\textbf{Embodied Interaction Supports Action-Based Entry into Generative AI}}
Embodied interaction allowed participants to begin engaging with generative AI through physical action rather than prompt formulation. Participants described the interaction as intuitive and approachable because they could immediately manipulate clay, produce sounds, or move their hands while observing the system's responses. This encouraged exploration even before they fully understood how the system interpreted their inputs. This finding aligns with TUI research showing how physical objects can couple representation and control and support understanding through manipulation and spatial arrangement \cite{ishiiTangibleBitsSeamless1997, wangCriticalRoleTangible2024, zajcPotentialsTangibleUser2012}. Prior work has also explored tangible interaction in accessible and inclusive contexts \cite{mcgookinClutchingStrawsUsing2010,barateMusicTangibleUser2023,  emvickeryEmbodiedInteractionDesign2022}. 

Participants similarly imagined that different embodied configurations might support people with different abilities and interaction preferences. However, these possibilities were suggested by participants rather than evaluated with relevant communities and should not be interpreted as demonstrated accessibility benefits. Recent work has further extended embodied interaction to AI literacy, using tangible interfaces to teach AI concepts, prompting, and generative capabilities \cite{longWhatAILiteracy2020, luptonFeelingYourData2017, colleyTangibleExplainableAI2022, lindrupPromptMachineTangible2025,marcalCreatAIUsingTangible2025,jeungShapeSwarmHandson2025}.

These accounts distinguish knowing how to begin acting from knowing how to steer the generated result. Familiar bodily actions gave participants an immediate starting point, while intentional control developed as they learned the system’s mappings. Embodied systems should therefore support both approachable entry and subsequent understanding of action–output relationships.

\subsection{\textbf{Prior Embodied Experience Shapes How Users Interact with AI}}
We found that the intuitiveness of embodied AI interaction depended not only on the interaction itself but also on participants' prior embodied experiences. Although participants engaged with all three probes, many found one configuration more natural or expressive because it aligned with their existing skills and creative practices. This finding aligns with theories of intuitive interaction, which describe intuitive use as drawing upon knowledge accumulated through prior experience rather than explicit instruction \cite{hurtienneDESIGNINTUITIVEUSE}. Event Segmentation Theory likewise suggests that people interpret new interactions using existing knowledge structures \cite{zacksEventStructurePerception2001}. Research in embodied cognition further demonstrates that domain-specific sensorimotor experience shapes perception and action, with musicians developing stronger multimodal integration \cite{proverbioMusicalExpertiseModulates2025,kajiharaActionperceptionCouplingViolinists2013} and dancers perceiving and anticipating movement differently from non-experts \cite{blasingSegmentationDanceMovement2015}. These perspectives help explain why the same configuration felt natural to some participants but less familiar to others, although expertise was not systematically measured in our study.

\subsection{\textbf{Design Considerations}}
Building on these findings, we propose four design considerations for embodied, real-time generative AI systems.

\textbf{Make action--output relationships legible and revisitable.}
\revised{Participants developed a stronger sense of agency as they learned how their actions shaped the output. Systems can support this by making mappings perceptible and by letting users revisit transient inputs, retain interaction states, or compare outputs from earlier actions. Our probes differed in how inputs persisted: clay arrangements remained available for inspection, sounds could not be revisited once produced, and hand poses had to be held or repeated. We did not isolate persistence as a factor, but these differences suggest that revisiting inputs may be especially useful when they are difficult to reproduce.}

\textbf{Preserve recognizable traces of the user's contribution.}
\revised{Participants welcomed unexpected outputs when they could still see their own influence, and read the same variation as lost control when they could not. Generated outputs should therefore retain identifiable traces of users' actions while allowing the AI to introduce meaningful variation.}

\textbf{Support adjustable generative variation.}
\revised{Participants differed in how much surprise they wanted. Letting users tune how far outputs depart from their input may accommodate different preferences for control and surprise.}

\textbf{Accommodate diverse forms of embodied expression.}
\revised{Intuitiveness depended on participants' prior embodied experience, so offering multiple input mappings or configurations may fit different skills and creative practices.}

These considerations suggest that extending generative AI beyond conventional screen-based input through embodied and spatial interactions requires attention not only to how people act, but also to how they understand and recognize their influence on evolving outputs.

\section{Limitations and Future Work}
This study has several limitations. First, the three probes differed along multiple design dimensions beyond input modality, including persistence, temporality, sensing fidelity, representational structure, bodily effort, prompt mappings, model configuration, inference settings, and generated content. Consequently, we interpret our findings as demonstrating how different embodied interaction configurations shape sense-making, agency, and co-creation, rather than as controlled comparisons between individual modalities. Future work could more systematically isolate specific dimensions—such as persistence, temporal continuity, mapping legibility, or representational fidelity—to better understand their individual contributions. We also did not systematically measure differences in update latency across probes, making it difficult to determine how variation in system responsiveness may have influenced participants' experiences.

Second, the study captured participants' initial encounters with the probes and cannot characterize how interaction strategies, perceived agency, or co-creation evolve over time. Participants were recruited primarily from creative and technical disciplines at a single institution, and prior embodied experience was not systematically measured. Because the mappings were introduced after an initial exploration phase, the transition from exploratory probing to intentional interaction was partly shaped by the study procedure. Likewise, comparisons with text prompting and non-real-time interaction reflect participants' prior experiences rather than controlled experimental conditions. Participants' accessibility observations were also speculative and require evaluation with relevant communities. Future work should examine longer-term use with more diverse participants and investigate how users learn and personalize embodied generative AI over time.

Finally, the current implementation imposed several technical limitations. The system regenerated the entire image whenever inputs changed, preventing region-specific edits and limiting incremental refinement during co-creation. In addition, the TouchDesigner-based audio pipeline could not reliably distinguish instrument frequencies, reducing the precision of the sound probe. Future work should explore more expressive and fine-grained mappings between embodied input and AI output.

\section{Conclusion}
In Spatial++, we investigated how embodied interaction shapes sense-making, perceived agency, and co-creation with real-time generative AI through three research probes using colored clay, sound, and hand poses and movements. Our findings reveal that these experiences are closely interconnected. Embodied action provided participants with an immediate way to engage the system, while real-time feedback supported experimentation and iterative sense-making. However, participants reported stronger agency only when they could understand and intentionally use the relationships between their actions and the evolving AI outputs. Co-creation emerged when participants could recognize their own influence in the generated results while the AI contributed meaningful generative variation. Together, these findings indicate that embodied generative AI systems should make action–output relationships legible, preserve recognizable traces of human contribution, support adjustable levels of generative variation, and accommodate diverse or personalizable forms of embodied expression. We hope this work motivates future research on embodied, real-time AI interfaces that position the body not merely as an input device, but as a medium for creative expression, sense-making, and human–AI co-creation.

\begin{acks}
We would like to thank Hayden Lee and Kimberly June Blacutt for laying the groundwork for the initial prototype, Eric Tang and the Daydream team for their support in developing the prototype, and all the participants who generously contributed their time and insights to this study.
\end{acks}

\section*{AI Tool Disclosure}
The authors used ChatGPT (OpenAI) to assist with language editing. All study design, data collection, analysis, interpretation of findings, and final manuscript content were developed and verified by the authors.

\bibliographystyle{ACM-Reference-Format}
\bibliography{References/library}

\appendix

\end{document}